\documentclass[11pt]{article}

\usepackage[T1]{fontenc}

\usepackage[utf8]{inputenc}

\usepackage{lmodern}

\usepackage[letterpaper,margin=1in]{geometry}

\usepackage{microtype}

\usepackage{setspace}

\usepackage{amsmath,amssymb,amsthm,mathtools,bm}

\usepackage{booktabs}

\usepackage{enumitem}

\usepackage{xcolor}

\usepackage{tikz}

\usetikzlibrary{arrows.meta,positioning,calc,backgrounds,shapes.geometric}

\usepackage[round,authoryear]{natbib}

\usepackage[colorlinks=true,allcolors=blue!50!black]{hyperref}

\usepackage[nameinlink,noabbrev]{cleveref}

\definecolor{sysA}{HTML}{4E79A7}

\definecolor{sysB}{HTML}{D07A46}

\definecolor{sysC}{HTML}{59A14F}

\definecolor{hl}{HTML}{F3E9D2}

\setlist{nosep,leftmargin=1.5em}

\newtheorem{proposition}{Proposition}

\newtheorem{definition}{Definition}

\newcommand{\TC}{\operatorname{TC}}

\newcommand{\W}{\operatorname{W}}
\newcommand{\Dbw}{D_{\mathrm{btw}}}

\title{\textbf{Between-system dependencies: the block level of higher-order 
interactions in network physiology}}

\author{Elka\"{i}oum M. Moutuou$^{1,}$\thanks{Corresponding author: \href{mailto:elkaioum.moutuou@concordia.ca}{elkaioum.moutuou@concordia.ca}}
\quad and\quad Habib Benali$^{1}$\\[4pt]
\small $^{1}$Department of Electrical and Computer Engineering, Concordia University, Montreal, QC, H3G 1M8, Canada}

\date{}

\begin{document}

\maketitle

\begin{abstract}
Network physiology investigates coordination among interacting physiological
systems. Higher-order analysis has extended this program beyond pairwise
couplings, but most applications consider either several units within one
system or a single representative variable from each of several systems. We
examine dependencies that involve groups of units from different physiological
systems. We first distinguish multivariate dependence, synergy and redundancy,
and structure that a specified pairwise model cannot reproduce. A
classification based on system profiles then separates the number of
participating variables from their distribution across systems. An exact
decomposition of total correlation isolates the dependence among multivariate
system blocks, and a minimal example shows that this dependence can be
positive when every cross-system pairwise mutual information vanishes. A
Gaussian example shows, in turn, that net synergy can occur without any
structure beyond pairwise statistics. Following the framework of focal
interaction systems, we distinguish focal analyses, organized around a focal
set of one or more units, from collective ones, and show that multifocal
dependencies cannot in general be reduced to unifocal ones. On the topological
side, we show that enforcing simplicial closure by the maximum entry cost of
subgroups reduces any inclusion-monotone score to a filtration determined by
its pairwise values, in single-layer as well as in layered constructions. We
then revisit crossimplicial bicomplexes and prove that their directional
homology decomposes into contributions attached to individual groups of the
other layer. Together, these results show that detecting a between-system
dependence, establishing that it exceeds a pairwise reference, and
representing it as a topological object are distinct operations, each
requiring its own tests. We discuss reference models, estimation and
validation for physiological recordings in this light.
\end{abstract}

\noindent\textbf{Keywords:} network physiology; higher-order interactions; synergy; redundancy; O-information; partial information decomposition; multilayer networks; brain--body interactions

\section{Introduction}
The growing field of network physiology arose from a question that cannot be
addressed within a single organ system: how do the brain, heart, lungs,
vasculature and muscles coordinate their dynamics to generate distinct
physiological states? Early studies addressed this question by representing physiological systems as
nodes of a network, and their pairwise couplings, estimated from simultaneous
recordings, as links. Applied to sleep, for example, this approach showed that the topology
of the network reorganizes from one sleep stage to the next, and that these
reorganizations track changes in physiological function
\citep{Bashan2012,Bartsch2015}. The program has since been formulated more
broadly as the construction of a human physiolome \citep{Ivanov2021}.

On the other hand, work in information theory and complex systems has shown that
pairwise descriptions can be incomplete. Statistical dependencies among three or
more variables may be redundant, when the same information is shared by several
variables, or synergistic, when information is present only in the joint state
of a group \citep{Williams2010,Rosas2019}. These concepts have recently
entered network physiology. O-information and its gradients have been applied to
neural recordings and to cardiovascular, cardiorespiratory and cerebrovascular
variability \citep{Stramaglia2021,Scagliarini2024}, and time- and
frequency-domain formulations have been developed for networks of stochastic
processes \citep{Faes2022}. Topological approaches based on hypergraphs and
simplicial complexes offer a complementary description of group structure
\citep{Battiston2020,Battiston2021,Bick2023}. 

The present work concerns a level of analysis at which these two aspects meet
and which, to our knowledge, has been examined less systematically than the
others. Scagliarini and colleagues noted that multivariate approaches in
physiology have mostly been used to study pairwise interactions between two
systems while conditioning on the others, rather than the collective
interaction of several systems \citep{Scagliarini2024}. Moreover, in most
current analyses, either all variables belong to a single system or each
system is represented by a single variable. The intermediate case, in which a
group of units within one system depends jointly on one or more units of
another system, has received comparatively little attention, although first
analyses of brain--heart multiplets have been reported \citep{Pinto2024}. This
case corresponds directly to physiological hypotheses about distributed
regulation, such as the dependence of heart rate variability on a configuration
of cortical and subcortical rhythms, or the joint dependence of a pattern of
cortical activity on respiratory phase and arterial pressure.

We combine information-theoretic and topological arguments. On the
information-theoretic side, we use an exact decomposition of total correlation
that isolates dependence among system blocks, together with two minimal
examples, one discrete and one Gaussian, that separate between-system
dependence from structure beyond a pairwise reference. On the topological side,
we show that a natural closure rule reduces any inclusion-monotone group score
to a clique filtration of its pairwise values, and we determine the
corresponding reduction for layered complexes. We then revisit crossimplicial
bicomplexes \citep{Moutuou2023} and prove that their directional homology
decomposes into the reduced homology of complexes attached to the simplices of
the other layer. This decomposition gives the cross-Betti numbers a direct
reading in terms of between-system relations. We hypothesize that physiological 
coordination involves dependencies between
multivariate configurations of distinct systems that are not fully
characterized by unit-level or pairwise descriptions. Testing this hypothesis
requires distinguishing three properties, namely the presence of
between-system dependence, its departure from pairwise reference models, and
the topological organization of the collective relations involved.
Together, these results show that detecting a collective dependence between
systems, establishing that it cannot be explained by a specified pairwise model,
and representing it as a higher-order topological object are three distinct
operations, each with its own tests, and that a result obtained at one step does
not carry over to the others.

The paper is organized as follows: \Cref{sec:meanings} separates three meanings of the term ``higher order'', and
\cref{sec:classification} classifies dependencies by order and by level.
\Cref{sec:decomposition} introduces the decomposition of total correlation and
the two minimal examples. \Cref{sec:focal} distinguishes focal and collective
dependencies between systems. \Cref{sec:representation,sec:layered} examine how
the choice of representation constrains what can be detected, including the
analysis of crossimplicial bicomplexes. \Cref{sec:open} discusses open
problems, and \cref{sec:reporting} proposes a reporting standard.

\section{What does ``higher order'' mean?}\label{sec:meanings}

The term ``higher-order interaction'' is used for three different objects,
which are not always distinguished in practice.

(i) The first is a \emph{group relation observed in the data}; that is, an event in
which a set of units participates, such as a synchronized burst, a detected
assembly or a simultaneous state transition. Such relations depend on the
criteria used to detect the events, and a hypergraph~\citep{Berge1976} can represent them without
requiring closure under subsets.

(ii) The second is a \emph{multivariate statistical dependence}, defined as a
property of the joint distribution of three or more variables. Total
correlation, interaction information, O-information and the synergistic and
redundant atoms of a partial information decomposition are examples
\citep{Williams2010,Rosas2019}. These quantities do not necessarily reflect
structure beyond pairwise statistics. In a jointly Gaussian system, the joint
distribution is determined by the covariance matrix, and therefore by pairwise
statistics, yet both net synergy and net redundancy can occur
\citep{Barrett2015}. We therefore use the term \emph{beyond-pairwise} only for
structure that a specified pairwise reference model does not reproduce. A
common reference is the maximum-entropy distribution consistent with all
pairwise marginals, whose divergence from the data equals the sum of the
connected informations of order three and higher
\citep{Amari2001,Schneidman2003}. Beyond-pairwise structure is thus relative to
the chosen reference. Rosas and colleagues further distinguished statistical
higher-order behaviors from higher-order mechanisms, the latter being explicit
many-body terms in the equations that generate the dynamics. The two need not
coincide, since pairwise mechanisms can produce higher-order statistical
dependencies, and the converse can also occur \citep{Rosas2022}.

(iii) The third is a \emph{combinatorial representation}, such as a hyperedge, a
simplex or a cell of a mathematical object on which topological or spectral
analysis is carried out \citep{Bick2023,Torres2021}.

The relation between these three objects should be stated in each analysis. A
simplex obtained by filling the cliques of a thresholded correlation matrix, as
in clique-complex analyses of neural data \citep{Giusti2015,Petri2014}, is
derived from pairwise statistics. It is neither an observed group event nor
evidence of beyond-pairwise structure. In what follows, we use ``multivariate
dependence'' for the second meaning, ``beyond-pairwise'' only with respect to a
stated reference model, and ``higher-order representation'' for the third.

\section{Classifying dependencies by order and level}\label{sec:classification}

Let $V$ be the set of observed variables and let
$\mathcal{S}=\{S_1,\ldots,S_m\}$ be a partition of $V$ into physiological
systems. The choice of partition is part of the scientific hypothesis. Systems
may be organs such as the brain, heart, lungs or vasculature, recording
modalities, or anatomical subsystems, and a variable may be a regional signal, a
band-limited amplitude or a beat-to-beat series.

\begin{definition}[Order, profile and level]\label{def:profile}
For a group $G\subseteq V$ with $|G|\ge 2$, the \emph{order} of $G$ is its
cardinality $|G|$, and its \emph{system profile} is the vector
\[
\pi(G)=\bigl(|G\cap S_1|,\ldots,|G\cap S_m|\bigr).
\]
The \emph{level} of $G$ is determined by its profile. Namely, the group is
\emph{within-system} if $\pi(G)$ has a single nonzero entry, and
\emph{between-system} otherwise. A between-system group is
\emph{unit-level} if every nonzero entry of $\pi(G)$ equals one, and is a
\emph{block} group if at least one entry is two or more. A group therefore has
one of three levels, namely within-system, unit-level between-system, or
block between-system.
\end{definition}

\begin{figure}[t]

\centering

\begin{tikzpicture}[font=\small,
  cell/.style={draw=black!45,rounded corners=3pt,minimum width=4.55cm,minimum height=3.05cm},
  a/.style={circle,fill=sysA,inner sep=1.9pt},
  b/.style={circle,fill=sysB,inner sep=1.9pt},
  c/.style={circle,fill=sysC,inner sep=1.9pt}]
\node[font=\bfseries] at (0,2.25) {Within one system};
\node[font=\bfseries,align=center] at (4.85,2.25) {Between systems,\\[-1pt]unit-level};
\node[font=\bfseries,align=center] at (9.7,2.25) {Between systems,\\[-1pt]block groups};
\node[font=\bfseries,rotate=90] at (-2.75,0) {Pairwise};
\node[font=\bfseries,rotate=90] at (-2.75,-3.35) {Order $\ge 3$};
\node[cell] (c11) at (0,0) {};
\node[cell] (c12) at (4.85,0) {};
\node[cell,fill=black!4] (c13) at (9.7,0) {};
\node[cell] (c21) at (0,-3.35) {};
\node[cell] (c22) at (4.85,-3.35) {};
\node[cell,fill=hl,draw=sysB,very thick] (c23) at (9.7,-3.35) {};
\node[a] (p1) at (-0.6,0.55) {}; \node[a] (p2) at (0.6,0.55) {};
\draw[thick,sysA] (p1)--(p2);
\node[align=center,font=\scriptsize] at (0,-0.65) {functional connectivity\\ graphs within an organ};
\node[a] (q1) at (4.85,0.85) {}; \node[b] (q2) at (4.85,0.0) {};
\draw[thick,black!60] (q1)--(q2);
\node[align=center,font=\scriptsize] at (4.85,-0.8) {organ-to-organ coupling\\(brain--heart, cardiorespiratory)};
\node[align=center,font=\scriptsize,text=black!55] at (9.7,0) {empty for order 2,\\ since a pair spanning two\\ systems has profile $(1,1)$};
\draw[sysA,thick,fill=sysA!18,rounded corners=7pt] (-0.98,-2.38)--(0.98,-2.38)--(0.28,-3.88)--(-0.28,-3.88)--cycle;
\node[a] at (-0.6,-2.65) {}; \node[a] at (0.6,-2.65) {}; \node[a] at (0,-3.55) {};
\node[align=center,font=\scriptsize] at (0,-4.3) {synergy and redundancy\\ among cortical regions};
\draw[black!55,thick,fill=black!8,rounded corners=7pt] (3.87,-2.38)--(5.83,-2.38)--(5.13,-3.88)--(4.57,-3.88)--cycle;
\node[a] at (4.25,-2.65) {}; \node[b] at (5.45,-2.65) {}; \node[c] at (4.85,-3.55) {};
\node[align=center,font=\scriptsize] at (4.85,-4.3) {one series per system\\(RR, SAP, respiration)};
\draw[sysB,thick,fill=sysB!22,rounded corners=7pt] (8.68,-2.22)--(10.78,-2.22)--(10.78,-2.98)--(10.05,-3.88)--(9.45,-3.88)--(8.68,-2.92)--cycle;
\node[a] at (9.0,-2.55) {}; \node[a] at (9.8,-2.45) {}; \node[a] at (10.45,-2.75) {};
\node[b] at (9.75,-3.55) {};
\node[align=center,font=\scriptsize] at (9.7,-4.3) {a group of units in one system\\ jointly dependent on another};
\end{tikzpicture}

\caption{Classification of statistical dependencies by order and by level
(\cref{def:profile}). Colors denote physiological systems. Lines denote
pairwise relations, and shaded regions denote group relations among three or
more units, which are not assumed to be composed of pairwise relations. The
highlighted cell contains block groups of order three or more spanning at least
two systems, the level that has received the least systematic treatment in the
studies cited in the text. The upper right cell is empty by definition.}

\label{fig:classification}

\end{figure}
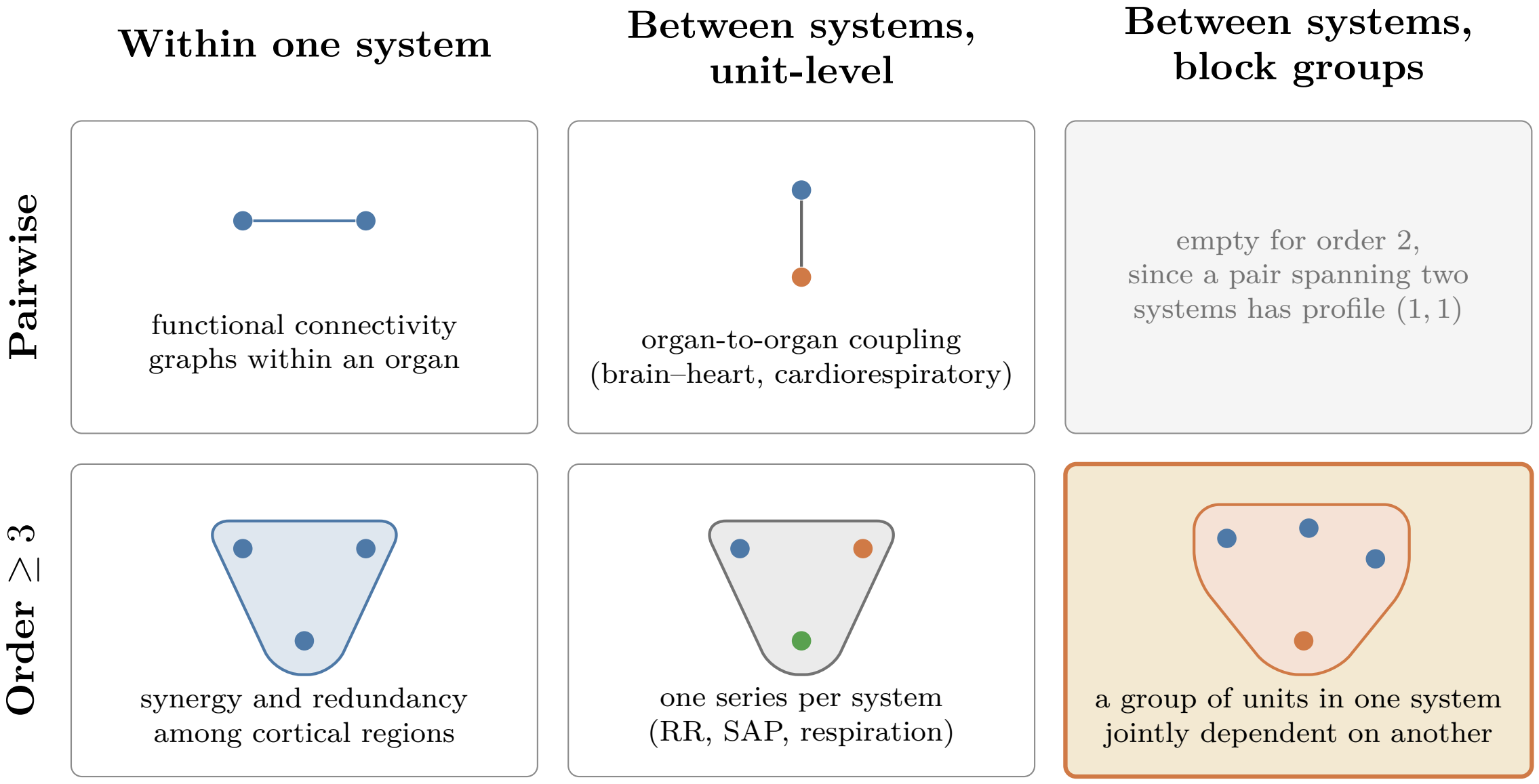

The order of a group counts its variables and does not by itself indicate
beyond-pairwise structure. Notice that the level records how these variables are
distributed across systems. Moreover, the two attributes are independent, and 
a between-system pair is necessarily unit-level, so
that block groups have order at least three. A dependence can thus be pairwise
and between systems, as in the coupling of a cortical rhythm with heart period,
or of order three or more within one system, as in synergistic cortical
subsystems \citep{Luppi2022,Varley2023}. Crossing the two attributes gives the
classification shown in \cref{fig:classification}.

Pairwise dependencies, within and between systems, form the basis of
graph-based network physiology \citep{Bashan2012,Bartsch2015}. Within-system
dependencies of order three or more have been studied extensively in
neuroscience \citep{Luppi2022,Varley2023,Santoro2023}. Unit-level
between-system dependencies of order three or more appear in cardiovascular,
cardiorespiratory and cerebrovascular analyses, in which each system is
summarized by one series \citep{Krohova2019,Faes2022,Scagliarini2024}. Block
groups between systems, in which at least one system contributes several
units, have received less systematic treatment in the studies we are aware of,
although a recent study has examined redundancy and synergy between groups of
brain signals and heart rate variability \citep{Pinto2024}.

The distinction matters for the questions that can be asked. Indeed, a unit-level
analysis can determine whether respiration, arterial pressure and heart period
interact synergistically. It cannot determine whether the cortical contribution
to cardiac regulation is carried by individual regions or only by their joint
configuration, because the cortex is either reduced to one variable or
excluded. Questions of this second type require block groups.

\section{Isolating the between-system term}\label{sec:decomposition}

To quantify dependence at the between-system level, we decompose a standard
measure of multivariate dependence according to the system partition. Recall that for a
discrete random vector $X$ with probability mass function $p$, the Shannon
entropy is
\[
H(X)=-\sum_{x}p(x)\log p(x),
\]
and for a continuous random vector with probability density $f$, the
differential entropy is
\[
H(X)=-\int f(x)\log f(x)\,dx,
\]
whenever the integral exists~\citep{Leinster2021}. Now for 
a set of variables $X_G=(X_i)_{i\in G}$, the
total correlation is
\[
\TC(X_G)=\sum_{i\in G}H(X_i)-H(X_G).
\]
Equivalently, $\TC(X_G)$ is the Kullback--Leibler divergence between the joint
distribution of $X_G$ and the product of its marginals. It is therefore
nonnegative, vanishes if and only if the variables are independent, and remains
well defined when continuous and discrete variables are combined, although
differential entropies themselves can be negative. Write $G_s=G\cap S_s$ for the
part of $G$ in system $S_s$, and $X_{G_s}$ for the corresponding block of
variables. Adding and subtracting $\sum_s H(X_{G_s})$ gives the identity
\begin{equation}
\TC(X_G)=\sum_{s=1}^{m}\TC(X_{G_s})+\Dbw(G;\mathcal S),
\qquad
\Dbw(G;\mathcal S)=\TC\bigl(X_{G_1},\ldots,X_{G_m}\bigr),
\label{eq:split}
\end{equation}
in which the first term collects the dependence within each system, and
$\Dbw(G;\mathcal S)$, the between-system dependence of $G$ relative to the
partition $\mathcal S$, is the total correlation among the blocks, each treated
as a single multivariate variable. For two systems, with $A=G\cap S_1$ and
$B=G\cap S_2$, the identity reads
\begin{equation}
\TC(X_{A\cup B})=\TC(X_A)+\TC(X_B)+I(X_A;X_B),
\label{eq:split2}
\end{equation}
so that $\Dbw(G;\mathcal S)=I(X_A;X_B)$. The quantity $\Dbw$ is the object of
the analyses that follow.

In particular, the between-system term may be accounted for by a single
cross-system pair, or it may contain dependence that is absent from every
pairwise marginal. The following example illustrates the second case. Let
$X_1$ and $X_2$ be independent fair binary variables in system $S_1$, and let
$Y=X_1\oplus X_2$, their exclusive-or (XOR), be a variable in system $S_2$.
Thus $Y=1$ when exactly one of $X_1,X_2$ equals $1$. Every pair of variables is
independent, so all pairwise mutual informations vanish, within and between
systems, and $\TC(X_1,X_2)=0$. Nevertheless $I(X_1,X_2;Y)=1$ bit, and by
\cref{eq:split} the entire dependence of the triplet lies between systems. This
dependence is also beyond pairwise in the sense of \cref{sec:meanings}. The
maximum-entropy distribution consistent with the pairwise marginals is uniform
on $\{0,1\}^3$, with entropy $3$ bits, whereas the joint distribution of the
triplet has entropy $2$ bits, so the two differ by $1$ bit. The O-information of
the triplet equals $-1$ bit, which identifies it as synergy-dominated
\citep{Rosas2019}.

Several common representations miss this dependence. A pairwise network of the
three variables is empty, whether its links are chosen within or across
systems. A unit-level analysis that represents $S_1$ by one of its units, such as
a representative channel, finds no dependence, since $Y$ is independent of
$X_1$ and of $X_2$. A scalar summary of $S_1$ preserves the dependence only if
it retains the function of the joint state that is relevant to $Y$. Here the
mean of $(X_1,X_2)$ determines $Y$, whereas either coordinate alone does not.
Whether a given summary is sufficient therefore has to be assessed against the
scientific question, and cannot be inferred from its dimension.

The example extends to noisy dynamics. Specifically, let $(X_{1,t})$ and $(X_{2,t})$ be
independent sequences of fair bits, and let
$Y_t=X_{1,t-\tau}\oplus X_{2,t-\tau}\oplus N_t$, where $N_t$ is an independent
Bernoulli variable with parameter $p\le 1/2$. Then
$I(X_{1,t-\tau},X_{2,t-\tau};Y_t)=1-h(p)$ bits, where $h$ is the binary entropy
function, while $I(X_{i,t-\tau};Y_t)=0$ for each source and every $p$. The
joint predictive dependence decreases with the noise level but remains absent
from each source--target relation. In physiological terms, the example is an
idealization of a target variable that responds to a relation among source
units, such as their relative phase, and to neither unit separately.

Two questions should therefore be kept apart. The first is whether $\Dbw(G;\mathcal S)$ is nonzero, 
which can be tested with a
null model that disrupts cross-system alignment while preserving within-system
structure. The second is whether the observed dependence exceeds what a
specified pairwise reference model reproduces. A positive answer to the first
question does not establish beyond-pairwise structure, and a positive answer to
the second does not establish a many-body physiological mechanism
\citep{Rosas2022}. In the XOR example, for instance, both answers are positive. Furthermore, 
a Gaussian
example shows that the two answers can differ. Let $X_1,X_2$ be independent
standard Gaussian variables in $S_1$, and let $Y=X_1+X_2+\varepsilon$ in $S_2$,
where $\varepsilon$ is an independent Gaussian variable with unit variance. Then
$I(X_1,X_2;Y)=\tfrac12\ln 3\approx 0.55$ nats and
$I(X_i;Y)=\tfrac12\ln\tfrac32\approx 0.20$ nats for each source. The
between-system term is positive, and since the joint information exceeds the
sum of the individual ones, the sources are net synergistic about $Y$. The
answer to the second question is nevertheless negative. A Gaussian
distribution is the maximum-entropy distribution for its covariance matrix, so
the pairwise reference reproduces it exactly \citep{Barrett2015}.

Two consequences are as follows. First, a block-level analysis requires that a system
be represented by more than one variable whenever the hypothesis concerns its
internal organization. Second, the between-system term in \cref{eq:split}
should be compared with pairwise summaries, such as the largest or the sum of
the mutual informations of cross-system pairs, and with the reference models
discussed in \cref{sec:open}. Such comparisons are descriptive, and do not
define a unique pairwise part of the between-system term.

\section{Focal and collective dependencies between systems}\label{sec:focal}

Between-system dependencies can be analyzed in two ways, which call for
different measures. The distinction follows the framework of focal interaction
systems \citep{Moutuou2026}. In this framework, each occurrence $a$ of an
interaction has a support $s(a)$, the set of participating units, and a focal
set $\varphi(a)\subseteq s(a)$, which records a distinguished reference role
within the interaction. An occurrence is unifocal if $|\varphi(a)|=1$,
multifocal if $|\varphi(a)|>1$, and non-focal if $\varphi(a)=\varnothing$. A
graph corresponds to the unifocal case, in which each vertex is the focus of its
neighborhood. We call a between-system dependence \emph{focal} when the analysis
assigns it a nonempty focal set, of one or several units, and
\emph{collective} when the focal set is empty and all members are treated
symmetrically.

Note that a focal relation is not the same object as a directed hyperedge. A directed
hyperedge is an ordered pair of vertex sets, a tail and a head, and encodes an
orientation from one to the other \citep{Gallo1993}. A focal relation is an
unordered support together with a distinguished subset of it. The focal set
specifies the question asked of the group, namely what the remaining members
jointly carry about the focal set. Its units need not be causal sources, and
they need not be the only participants whose state changes
\citep{Moutuou2026}. When an application requires source--target partitions or
role labels, these are additional data on the same occurrence and are not part
of its focality. Whether a focal dependence also has a temporal or causal
direction is a separate empirical question.

In the between-system setting, we consider a support $G=A\cup F$, with a focal
set $F\subseteq S_2$ of one or several units and remaining members
$A\subseteq S_1$. Following the usage of partial information decomposition, we
call $X_F$ the target and the units of $A$ the sources. These terms refer to
roles in the decomposition and not to a direction of influence. Suitable
quantities include the joint information $I(X_A;X_F)$, its partial information
decomposition into unique, redundant and synergistic atoms, with the units of
$A$ as sources and $X_F$ as a joint target \citep{Williams2010}, and the
whole-minus-sum quantity
\begin{equation}
\W_F(A)=I(X_A;X_F)-\sum_{a\in A}I(X_a;X_F).
\label{eq:wms}
\end{equation}
For two sources, $\W_F(A)$ equals the synergistic atom minus the redundant
atom of the decomposition, so its sign indicates which of the two dominates. A
zero value can conceal nonzero contributions of both types, and for larger
source sets the interpretation depends on the multiplicities with which the
atoms enter the sum. In the XOR example of \cref{sec:decomposition}, with focal
set $\{Y\}$, $\W_{\{Y\}}(\{X_1,X_2\})=1$ bit, and if instead $X_1=X_2=Y$, the
same quantity equals $-1$ bit. A positive value indicates net synergy within the
chosen decomposition but not beyond-pairwise structure, as the Gaussian example
of \cref{sec:decomposition} shows.

For dynamic data, the same constructions apply to predictive quantities, such
as the information that the past of $A$ provides about the present of $X_F$
beyond the past of $X_F$ itself. This quantity generalizes transfer entropy to
block sources and block targets \citep{Schreiber2000,Faes2022}. The choice of a
focal set describes the inferential question, and mutual information, being
symmetric, does not establish a direction of control. Predictive quantities
introduce a temporal asymmetry, but common inputs and unobserved variables
remain possible explanations. Focal dependencies are relevant to physiological
questions of regulation. A unifocal example is the dependence of heart period
on central autonomic activity. A multifocal example is the joint dependence of
heart period and arterial pressure, taken together as the focal set, on a
configuration of cortical rhythms.

A collective, or non-focal, between-system dependence involves a support
$G=A\cup B$ with $A\subseteq S_1$ and $B\subseteq S_2$, and treats all its
members symmetrically. The decomposition \cref{eq:split}, the O-information
$\Omega(X_G)$ and its gradients \citep{Rosas2019,Scagliarini2024} are suited to
this case. A block increment such as $\Omega(X_{A\cup B})-\Omega(X_A)$
describes how the balance between redundancy and synergy changes when $B$ is
included. Its interpretation depends on the reference group, and it does not
isolate a unique mechanism. Collective analyses are suited to hypotheses about
coordinated states, such as the joint reorganization of cortical, cardiac and
respiratory activity at sleep stage transitions \citep{Bashan2012}.

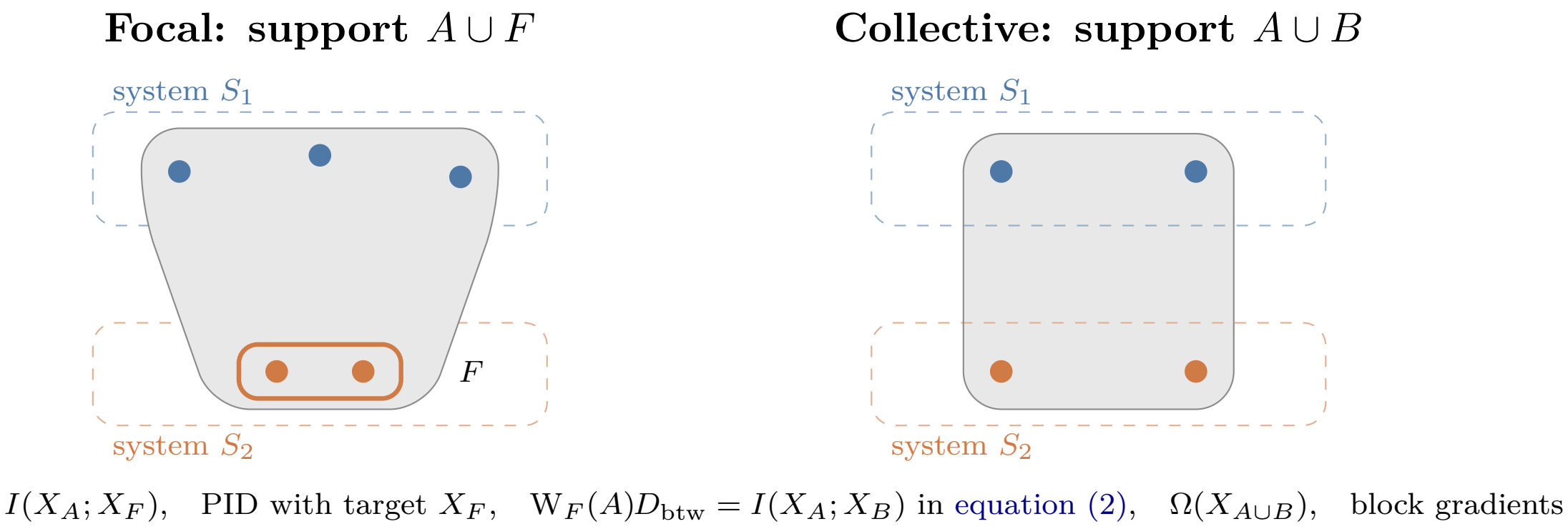
\begin{figure}[t]

\centering

\begin{tikzpicture}[font=\small,>=Latex,
  a/.style={circle,fill=sysA,inner sep=2.1pt},
  b/.style={circle,fill=sysB,inner sep=2.1pt}]
\begin{scope}
\node[font=\bfseries] at (0,2.65) {Focal: support $A\cup F$};
\draw[sysA!60,rounded corners=6pt,dashed] (-2.1,0.85) rectangle (2.1,1.9);
\node[sysA,font=\scriptsize,anchor=west] at (-2.05,2.08) {system $S_1$};
\draw[sysB!60,rounded corners=6pt,dashed] (-2.1,-1.0) rectangle (2.1,-0.05);
\node[sysB,font=\scriptsize,anchor=west] at (-2.05,-1.2) {system $S_2$};
\draw[black!45,fill=black!9,rounded corners=10pt] (-1.65,1.75)--(1.65,1.75)--(1.65,1.0)--(1.0,-0.85)--(-1.0,-0.85)--(-1.65,1.0)--cycle;
\node[a] at (-1.3,1.35) {}; \node[a] at (0,1.5) {}; \node[a] at (1.3,1.3) {};
\draw[sysB,very thick,rounded corners=5pt] (-0.75,-0.75) rectangle (0.75,-0.25);
\node[b] at (-0.4,-0.5) {}; \node[b] at (0.4,-0.5) {};
\node[font=\scriptsize,anchor=west] at (1.15,-0.5) {$F$};
\node[align=center,font=\scriptsize] at (0,-1.75) {$I(X_A;X_F)$,\quad PID with target $X_F$,\quad $\W_F(A)$};
\end{scope}
\begin{scope}[xshift=7.2cm]
\node[font=\bfseries] at (0,2.65) {Collective: support $A\cup B$};
\draw[sysA!60,rounded corners=6pt,dashed] (-2.1,0.85) rectangle (2.1,1.9);
\node[sysA,font=\scriptsize,anchor=west] at (-2.05,2.08) {system $S_1$};
\draw[sysB!60,rounded corners=6pt,dashed] (-2.1,-1.0) rectangle (2.1,-0.05);
\node[sysB,font=\scriptsize,anchor=west] at (-2.05,-1.2) {system $S_2$};
\node[a] (c1) at (-0.9,1.35) {}; \node[a] (c2) at (0.9,1.35) {};
\node[b] (d1) at (-0.9,-0.5) {}; \node[b] (d2) at (0.9,-0.5) {};
\begin{scope}[on background layer]
\fill[black!9,rounded corners=10pt] (-1.25,1.7) -- (1.25,1.7) -- (1.25,-0.85) -- (-1.25,-0.85) -- cycle;
\end{scope}
\draw[black!45,rounded corners=10pt] (-1.25,1.7) -- (1.25,1.7) -- (1.25,-0.85) -- (-1.25,-0.85) -- cycle;
\node[align=center,font=\scriptsize] at (0,-1.75) {$\Dbw=I(X_A;X_B)$ in \cref{eq:split2},\quad $\Omega(X_{A\cup B})$,\quad block gradients};
\end{scope}
\end{tikzpicture}

\caption{Two forms of between-system dependence, each drawn as a single group
relation (shaded region). The left panel shows a focal dependence, that is, an
unordered support in which a subset $F$ of units of system $S_2$ is
distinguished as the focal set (outlined). The case shown is multifocal, with
$|F|=2$, and the unifocal case has $|F|=1$. The analysis asks what the units of
$A\subseteq S_1$ jointly carry about $X_F$. The focal set records a reference
role and implies no direction of influence, so the relation is not a directed
hyperedge. The right panel shows a collective dependence among units of two
systems, with an empty focal set. The same data can support both readings, and
the hypothesis determines which one is tested.}

\label{fig:focal}

\end{figure}

Multifocal analyses cannot be reduced to unifocal ones. By the chain rule,
$I(X_A;X_F)\ge I(X_A;X_f)$ for every $f\in F$, so a unifocal dependence on $f$
implies a dependence on every focal set that contains $f$. The converse does
not hold. The quantity $I(X_A;X_F)$ can be positive while $I(X_A;X_f)=0$ for
every $f\in F$, when the information is carried by the joint state of the focal
set. Exchanging the roles of the two systems in the XOR example of
\cref{sec:decomposition} gives such a case, with a focal set of two units.
Similarly, the between-system term $I(X_A;X_B)$ of a collective analysis bounds
$I(X_A;X_F)$ from above for every $F\subseteq B$. The focal set should therefore
be stated explicitly, and its size should follow the physiological hypothesis.

\section{How representation constrains detection}\label{sec:representation}

Topological analysis on biological systems requires a combinatorial object. Simplicial complexes, the
objects most commonly used for this purpose~\citep{Sizemore2018}, are closed under taking subsets,
that is, every subset of a simplex is itself a simplex. When a complex is built
from scores assigned to groups, a closure rule is needed to maintain this
property along a filtration. A simple rule assigns to each group the largest
entry cost among its subgroups, so that a group never enters before its faces.
The following statement describes how this rule behaves for a broad class of
information scores. Here a score defined on groups of at least two units is
used, all single units being present from the start of the filtration.

\begin{proposition}\label{prop:closure}
Let $s$ be a score defined on groups of size at least two and nondecreasing
under inclusion, so that $G'\subseteq G''$ implies $s(G')\le s(G'')$. Define the
entry cost $c(G)=-s(G)$ and the closed cost
\[
r(G)=\max_{G'\subseteq G,\ |G'|\ge 2} c(G').
\]
Then $r(G)=-\min_{\{i,j\}\subseteq G}s(\{i,j\})$. Consequently, the sublevel
filtration $\{G: r(G)\le t\}$ coincides with the clique filtration of the
weighted graph with edge weights $s(\{i,j\})$.
\end{proposition}

\begin{proof}
Every subgroup $G'$ with $|G'|\ge 2$ contains a pair $\{i,j\}$, and
monotonicity gives $c(G')\le c(\{i,j\})$. The maximum of $c$ over subgroups is
therefore attained on a pair. A group enters at level $t$ if and only if every
pair it contains satisfies $s(\{i,j\})\ge -t$, which is the definition of a
clique at that threshold.
\end{proof}

The statement is elementary, but it has a methodological consequence. A closure
step introduced only to make the construction simplicial can remove the
higher-order information that the analysis was designed to retain. Total
correlation satisfies the hypothesis, since
$\TC(X_{G\cup\{k\}})=\TC(X_G)+I(X_k;X_G)\ge\TC(X_G)$, and its value on a pair
is the mutual information. Applied to total correlation, the closure rule
therefore yields the clique filtration of the pairwise mutual information
graph, and the values of the score on larger groups have no effect on the
result. In the XOR example of \cref{sec:decomposition}, all pairs have zero
mutual information, so the triplet enters at the same level as a triplet of
independent variables, although its total correlation is one bit.

For layered constructions, the conclusion depends on which subsets count as
faces. Consider cells $(\sigma,\tau)$, with $\sigma$ a group in system $S_1$
and $\tau$ a group in $S_2$, closed under deleting vertices in either
coordinate (\cref{sec:layered}), and regard a score on $(\sigma,\tau)$ as a
score on the group $\sigma\cup\tau$. If only cells with both coordinates
nonempty carry scores, every such subcell of $(\sigma,\tau)$ contains a
cross-edge $(\{v\},\{w\})$ with $v\in\sigma$ and $w\in\tau$, and the argument
of \cref{prop:closure} shows that the closed cost is determined by the scores
of these cross-edges. The resulting filtration is the biclique filtration of
the weighted bipartite graph of cross-system pairs, in which within-system
pairs play no role. If cells with one empty coordinate, which are within-system
simplices, also carry scores, within-system pairs enter as well, and the
filtration becomes the clique filtration of the full pairwise graph, as in the
crossimplicial construction of \citet{Moutuou2023}. If closure is applied only in
the first coordinate, with $\tau$ held fixed, the closed cost is determined by
the scores of the cells $(\{v\},\tau)$. In each case, a monotone score is
reduced to its values on the smallest admissible cells.

For signed or non-monotone quantities, such as O-information or whole-minus-sum
statistics, \cref{prop:closure} does not apply, and the outcome depends on how
scores are converted into entry costs. In particular, a face-based entry rule
may delay or suppress a group with strong synergy and weak pairwise scores.
Simplicial closure does not impose a unique filtration, however, and a complex
constructed directly from observed group events may retain collective
information.

These observations bear on the choice of construction, and at least three
options are available.
\begin{enumerate}
\item When the scientific question concerns beyond-pairwise structure, the
groups and their scores can be retained as a weighted hypergraph without
closure, using statistically validated hyperedges with appropriate null models
\citep{Musciotto2021}. When a topological summary is required, homology
theories defined for families of sets that are not closed under subsets, such
as the embedded homology of hypergraphs \citep{Bressan2016}, can be used.
\item Entry costs can be derived from quantities that target the property of
interest; namely synergistic atoms, whole-minus-sum terms or O-information
gradients for net synergy and redundancy, and the divergence from a pairwise
reference model for beyond-pairwise structure. Redundancy-dominated and
synergy-dominated groups can then be analyzed in separate filtrations, so that
the sign of the dependence is not mixed with its magnitude. As noted in
\cref{sec:meanings}, the first group of quantities does not by itself indicate
beyond-pairwise structure.
\item Departures from closure can be treated as the signal. Santoro and
colleagues studied higher-order co-fluctuations in multivariate time series and
identified group patterns whose strength exceeds that of the pairwise patterns
they contain \citep{Santoro2023}. Counting and localizing such departures is
informative precisely where a closed complex would not register them.
\end{enumerate}

Clique and Vietoris--Rips filtrations of pairwise scores remain appropriate when
the hypothesis concerns geometric organization induced by pairwise proximity
\citep{Giusti2015,Petri2014}. But in that case, the result should be described as
the topology of pairwise data.

\section{Layered representations of between-system structure}\label{sec:layered}

A representation of between-system dependence should retain both the system
membership of each unit and the group relations that cross system boundaries. A
multilayer network preserves the former but restricts interlayer connections to
pairs \citep{Kivela2014}. Crossimplicial
multicomplexes and cell multicomplexes extend this description in different
ways \citep{Moutuou2023,Sardellitti2025}. In each case, the
choice of cells and of their faces remains a modeling decision, particularly
when group relations are inferred from data and not directly observed. In this
section, we recall the crossimplicial construction of \citet{Moutuou2023} and
show that its directional homology decomposes into contributions attached to
individual groups of the other layer.

For two disjoint vertex sets $V_1$ and $V_2$, a crossimplicial bicomplex
$\mathcal X$ is a finite family of pairs $(\sigma,\tau)$, with
$\sigma\subseteq V_1$ and $\tau\subseteq V_2$ not both empty, that is closed
under deleting a vertex in either coordinate \citep{Moutuou2023}. We write
$\mathcal X_{k,l}$ for the set of pairs with $|\sigma|=k+1$ and $|\tau|=l+1$,
so that $k=-1$ or $l=-1$ indicates an empty coordinate. The pairs in
$\mathcal X_{k,-1}$ and in $\mathcal X_{-1,l}$ form the simplicial complexes of
the two layers, and the pairs with $k,l\ge 0$ are called cross-cells. Let
$C_{k,l}$ be the vector space over a field $\Bbbk$ spanned by
$\mathcal X_{k,l}$. Given fixed orderings of $V_1$ and $V_2$, the horizontal
boundary $\partial^{(1)}:C_{k,l}\to C_{k-1,l}$ deletes the vertices of $\sigma$
with alternating signs, and the vertical boundary
$\partial^{(2)}:C_{k,l}\to C_{k,l-1}$ acts in the same way on $\tau$. Both
operators square to zero, and they commute, since they act on different
coordinates. A total differential is obtained by introducing the usual
degree-dependent sign in one direction. Here we consider only the directional
homologies $H^{(1)}_{\bullet,l}$ and $H^{(2)}_{k,\bullet}$ of the two
boundaries, which underlie cross-homology \citep{Moutuou2023}.

\begin{proposition}[Directional decomposition]\label{prop:fibres}
Fix $l\ge0$. For each $\tau$ with $(\varnothing,\tau)\in\mathcal X_{-1,l}$, let
\[
K_\tau=\{\sigma\subseteq V_1:\sigma\ne\varnothing,\ (\sigma,\tau)\in\mathcal
X\}.
\]
Then $K_\tau$ is a (possibly empty) simplicial complex on $V_1$, and there are
isomorphisms of chain complexes and of homology
\[
\bigl(C_{\bullet,l}(\mathcal X),\partial^{(1)}\bigr)\cong
\bigoplus_{\tau}\widetilde C_\bullet(K_\tau),\qquad
H^{(1)}_{k,l}(\mathcal X)\cong\bigoplus_{\tau}\widetilde H_k(K_\tau)
\quad (k\ge -1),
\]
where $\widetilde C_\bullet$ denotes the augmented chain complex, with
$\widetilde C_{-1}(K_\tau)$ spanned by $(\varnothing,\tau)$, and
$\widetilde H_\bullet$ denotes reduced homology, with the convention
$\widetilde H_{-1}(\varnothing)\cong\Bbbk$.
\end{proposition}

\begin{proof}
Closure under deletion implies that $K_\tau$ is closed under taking nonempty
subsets, and that $(\varnothing,\tau)\in\mathcal X$ whenever
$(\sigma,\tau)\in\mathcal X$. Every basis element of $C_{k,l}$ has a unique
second coordinate $\tau$, which $\partial^{(1)}$ leaves unchanged. On a cell
$(\{v\},\tau)$, the horizontal boundary returns $(\varnothing,\tau)$, which is
the augmentation map of $K_\tau$. The horizontal chain complex in row $l$ is
therefore the direct sum over $\tau$ of the augmented chain complexes of the
$K_\tau$, and the statement on homology follows because kernels and images
commute with finite direct sums.
\end{proof}

We call the dimensions of the groups $H^{(1)}_{k,l}(\mathcal X)$ the
horizontal cross-Betti numbers. By \cref{prop:fibres},
$\dim H^{(1)}_{0,l}(\mathcal X)$ is the sum, over all nonempty $K_\tau$, of the
number of connected components of $K_\tau$ minus one, and
$\dim H^{(1)}_{-1,l}(\mathcal X)$ counts the simplices $\tau$ of the second
layer that belong to no cross-cell. If the horizontal complex is truncated at
$k=0$, the same decomposition holds with unreduced homology, and
$\dim H^{(1)}_{0,l}$ then counts components. Higher degrees record cycles in
the family of first-layer groups that form cross-cells with a fixed $\tau$. For
a cardiac variable $\tau=\{w\}$, for example, $K_\tau$ collects the cortical
groups that form cross-cells with $w$, and its degree-zero term indicates
whether these groups form one connected family or several separate ones. A
corresponding decomposition holds in the vertical direction. Under the
finite-dimensional Hodge correspondence, the kernels of the cross-Laplacians
recover these dimensions, provided the boundary operators and inner products
follow consistent conventions \citep{Moutuou2023}.

A small example shows what these invariants record. Let $V_1=\{a,b,c\}$
consist of three cortical units and $V_2=\{w\}$ of a cardiac variable, and let
$\mathcal X$ be generated by the cross-cells $(\{a,b\},\{w\})$ and
$(\{c\},\{w\})$, together with all cells obtained from them by deleting
vertices. Then $K_{\{w\}}$ consists of the edge $\{a,b\}$ and the isolated
vertex $\{c\}$. It has two components, so that
$H^{(1)}_{0,0}(\mathcal X)\cong\Bbbk$, and the cortical units related to $w$
fall into two separate families. If the cross-cells $(\{a,c\},\{w\})$ and
$(\{b,c\},\{w\})$ are added, but $(\{a,b,c\},\{w\})$ is not, $K_{\{w\}}$
becomes the boundary of a triangle. In that case
$H^{(1)}_{0,0}(\mathcal X)=0$ and $H^{(1)}_{1,0}(\mathcal X)\cong\Bbbk$. Every
pair of cortical units then forms a selected cross-cell with $w$, while the
three units together do not.

These invariants describe the topology of relations that a prior criterion has
selected. Cross-homology does not detect synergy or beyond-pairwise structure,
but characterizes how the selected cross-cells are organized. In the example
above, the one-dimensional class carries no information on whether the
selected pairs are synergistic, direct or causal, and its existence depends on
the decision not to select the triple. The physiological interpretation of
these invariants therefore requires knowledge of how each cross-cell was
selected. An observed cross-layer association is compatible, in particular,
with common input, indirect dependence and measurement artifacts. Neither a
cross-Betti number nor a Laplacian eigenvalue, by itself, identifies
information transfer or physiological regulation.

\section{From recordings to cross-cells}\label{sec:construction}

Now consider a block $A$ of cortical units, with signals $X_A$, and a cardiac
variable $Y$. For a candidate subset $U\subseteq A$, an empirical score such as
$I(X_U;Y)$ measures the association between the units of $U$ and the target,
whereas $\W_{\{Y\}}(U)$ in \cref{eq:wms} measures the net balance of
target-related information across these units. Neither score yields a family
of cross-cells that is closed under taking subsets. Since $I(X_U;Y)$ is
nondecreasing in $U$, the subsets whose score exceeds a threshold form a family
closed under taking supersets, while the corresponding family for
$\W_{\{Y\}}(U)$ has no closure property in general. An analysis that builds
cross-cells from such scores should therefore specify the threshold, the
significance test, the closure rule and the meaning attached to each cell.

The XOR relation of \cref{sec:decomposition}, with $Y$ read as the cardiac
variable, illustrates the consequences. All three pairwise mutual informations
vanish, whereas $I(X_1,X_2;Y)=1$ bit. A procedure that selects the cross-cell
$(\{X_1,X_2\},\{Y\})$ only if its cross-edge faces $(\{X_1\},\{Y\})$ and
$(\{X_2\},\{Y\})$ are significant will reject this relation, even with exact
estimation. Keeping the validated triplet as a labeled hyperedge preserves the
group relation. Adding its missing faces to obtain a crossimplicial complex
changes the represented relation, and this step should be taken into account in the analysis.
Alternatively, one may study the topology of a different and explicitly defined
relation, such as pairwise proximity, without claiming that it encodes the XOR
dependence.

The XOR construction is a controlled information-theoretic example and not a
model of a specific brain--heart mechanism. A more realistic scenario indicates
how the same reasoning would apply to recordings. Let $A$ contain band-limited
amplitudes of a few cortical sources, for example in regions of the central
autonomic network, let heart period $Y$ form the focal set, and let respiration
$R$ and systolic arterial pressure $P$ be recorded as well. Both influence heart
period, through respiratory sinus arrhythmia and the baroreflex, and both may
covary with cortical activity. The estimand should therefore condition on them,
for example through the conditional predictive information
\[
I\bigl(X_U^{-};Y_t\,\big|\,Y^{-},R^{-},P^{-}\bigr),
\]
where the superscript $-$ denotes the past of a process up to time $t-1$. This
is appropriate if $R$ and $P$ act as common factors. If they mediate part of a
cortical influence on heart period, conditioning removes part of the
coordination under study, and results with and without conditioning should be
reported. This quantity would be estimated at prespecified lags, tested against
surrogates suited to conditional independence, and compared with a pairwise
reference model that preserves the joint distribution within each system. 
Shifting the cortical block as a whole is not suitable here,
since it also breaks its relations with $R$ and $P$. Permutations restricted to
samples with similar values of the conditioning variables preserve these
relations \citep{Runge2017}. The subsets $U$ retained by both tests are
candidates for representation, either as a labeled hypergraph or, when their
closure properties are scientifically justified, as crossimplicial cells. A
topological analysis should report the validated relations alongside the
completed complex, so that the changes introduced by closure can be assessed.

\section{Open problems}\label{sec:open}

\paragraph{Estimation across heterogeneous signals.}

Between-system analyses combine signals that differ in sampling rate, temporal
scale and measurement physics, such as electroencephalographic or
magnetoencephalographic sources at millisecond resolution, beat-to-beat
cardiovascular series, breath-by-breath respiration and slow hemodynamic
signals. Information quantities on block groups require a common time base,
decisions on resampling and lag structure, and estimators that remain reliable
as the block dimension grows. Parametric approaches based on vector
autoregressive models provide closed-form quantities in the time and frequency
domains and are a reasonable starting point \citep{Faes2022}, although they
capture only linear dependence. Extending them to blocks of different
dimensions, with explicit control of model order, is a concrete methodological
goal.

\paragraph{Reference models for the two questions.}
The two questions of \cref{sec:decomposition} call for different reference
models. The first question asks whether between-system dependence exceeds what
is expected when the systems are misaligned. The corresponding null model
should disrupt cross-system alignment while keeping the within-system
structure relevant to the question. Independent shuffling of individual
variables also destroys within-system structure and can therefore yield an
inappropriate null distribution. Under stationarity, and with suitable
treatment of boundaries, shifting all variables of one system jointly by a
common lag preserves their internal temporal relationships while disrupting
cross-system alignment. A shared phase randomization may preserve selected
second-order properties, but it does not guarantee that the full within-system
dependence is preserved \citep{Theiler1992,Lancaster2018}. A significant result
establishes between-system dependence, and not beyond-pairwise structure.

The second question asks whether the observed statistic exceeds what a
pairwise model reproduces. The reference should then preserve specified
pairwise marginals or moments, for example through a pairwise maximum-entropy
model \citep{Schneidman2003}. A covariance-matched Gaussian reference tests a
narrower hypothesis, since deviations from it can reflect nonlinear pairwise
relationships or non-Gaussian marginals as well as beyond-pairwise
organization. A significant result establishes a departure from the chosen
pairwise model, and not a many-body physiological mechanism. In both cases, the
constraints, the test statistic and the inferential interpretation should be
stated explicitly, since no single pairwise reference defines beyond-pairwise
structure uniquely.

A global pairwise reference has a limitation in the between-system setting.
Specifically, since it constrains only pairwise marginals, it also replaces the multivariate
structure within each system by its pairwise approximation, so that a
departure from it may originate within a system. A better adapted reference
preserves the joint distribution of each block and the pairwise marginals of
all cross-system pairs, and has maximal entropy under these constraints,
\[
P^{\star}=\arg\max_{Q} H(Q)\quad\text{subject to}\quad
Q_{G_s}=P_{G_s}\ (1\le s\le m),\qquad
Q_{ij}=P_{ij}\ (i\in S_s,\ j\in S_t,\ s\ne t),
\]
where $P$ is the distribution of $X_G$ and subscripts denote marginals. The
data distribution satisfies these constraints, so the feasible set is not
empty. For discrete variables, $P^{\star}$ can be computed by iterative
proportional fitting, and the divergence $D(P\,\|\,P^{\star})=H(P^{\star})-H(P)$
measures the between-system structure that is not accounted for by
cross-system pairs. It equals $1$ bit in the XOR example and vanishes in the
Gaussian example. For continuous recordings of high dimension, estimating
$P^{\star}$ remains difficult. Relating groups of variables while respecting
their internal structure is also the principle of multiple factor analysis
\citep{Escofier1994}.

\paragraph{Block dimension.}

Joint information never decreases when variables are added to a block, that is,
$I(X_{A\cup\{a\}};Y)\ge I(X_A;Y)$. An increase obtained by enlarging the block
is therefore not, by itself, evidence that the added unit contributes, and the
finite-sample bias of most estimators also grows with dimension. Comparisons
should be made at matched block dimension, or through conditional increments
such as $I(X_a;Y\mid X_{A\setminus\{a\}})$, assessed against the same reference
models. The dependence of the results on the length of the analysis window and
on the physiological time scale should be reported as well.

\paragraph{Selection and multiplicity.}

The number of block groups grows combinatorially with the number of units per
system. When source blocks are searched for a fixed target, as in studies that
look for groups of brain signals with maximal redundancy or synergy with heart
rate variability \citep{Pinto2024}, the null distribution should be obtained by
repeating the full search on each surrogate. Hierarchical strategies, which
first test for between-system dependence at a given order and only then
localize the groups, can reduce the burden of multiple comparisons.

\paragraph{State dependence and nonstationarity.}

Physiological coordination changes with sleep stage, posture, exercise, stress
and disease \citep{Bashan2012,Bartsch2015}. Between-system quantities should be
estimated within states and compared across states, with explicit treatment of
the uncertainty in state segmentation and of repeated measures within
participants. Confidence intervals should account for temporal dependence, for
example through block resampling with an appropriately chosen block length.

\paragraph{Behavior, mechanism and validation.}

A between-system synergy statistic is a property of a joint distribution and
does not identify a many-body mechanism \citep{Rosas2022}. Perturbations with
established physiological effects, such as controlled breathing, head-up tilt
or task contrasts, offer opportunities for validation. The expected changes in
the selected statistics should be specified before the analysis, since their
direction cannot be inferred from the perturbation alone. Out-of-sample
prediction of physiological or clinical variables, compared against pairwise
and unit-level baselines, can quantify the added value of a block-level
description.

\section{Reporting recommendations}\label{sec:reporting}

The preceding sections suggest that an analysis of between-system dependence
should report the following items.
\begin{enumerate}
\item The system partition $\mathcal{S}$, the variables assigned to each
system, and the rationale for this assignment.
\item The level of each reported dependence according to \cref{def:profile},
namely within-system, unit-level or block, and whether the dependence is
analyzed as focal, with its focal set, or as collective (\cref{sec:focal}).
\item The estimand and estimator, including bias correction, time base and lag
structure, together with the block dimensions compared and the way gains due
to added variables were controlled.
\item The within-system and between-system terms, with
comparisons to pairwise summaries, bearing in mind that such comparisons do
not define a unique pairwise part.
\item The reference models and the question each one addresses, including a
null model that preserves within-system structure and, for any claim of
beyond-pairwise structure, an explicit pairwise reference model, with the full
selection procedure repeated under each.
\item For any topological summary, the validated group relations, the closure
rule and the filtration, together with a statement of whether
\cref{prop:closure} applies.
\item The pairwise and unit-level baselines, and any validation by perturbation
or out-of-sample prediction.
\end{enumerate}

\section{Conclusion}

Network physiology is concerned with interactions between physiological systems, and
higher-order analysis with dependencies that pairwise descriptions do not
capture. The two meet at block-level between-system dependencies, in which
groups of units from different systems are jointly related. This level can be
defined precisely and studied with existing information-theoretic quantities.
An exact decomposition of total correlation isolates the dependence among
system blocks, and the XOR example shows that such dependence can be invisible
to pairwise and to unit-level analyses. Establishing that it exceeds a
specified pairwise model requires a further test, since, as the Gaussian
example shows, a measure of net synergy does not answer this question by
itself. When the analysis is organized around a focal set, multifocal
dependencies cannot in general be reduced to unifocal ones, so the focal set
is part of the hypothesis and should be stated as such.

The choice of representation also matters. A closure rule that is adequate for
pairwise proximity reduces monotone information scores to pairwise
filtrations, in single-layer and in layered constructions, and can delay or
suppress synergistic groups. For crossimplicial bicomplexes, the directional
homology decomposes into contributions attached to individual groups of the
other layer, which gives the cross-Betti numbers a direct reading in terms of
between-system relations. These invariants describe the organization of
relations selected by a prior criterion and do not, by themselves, detect
synergy or beyond-pairwise structure. Layered representations that keep
system identity, combined with closure-aware constructions and with null
models that preserve within-system structure, offer one way to test hypotheses
about distributed physiological coordination at the level at which these
hypotheses are usually formulated. In each application, detecting a
between-system dependence, showing that it exceeds a pairwise reference, and
representing it topologically should be reported as separate steps.

\section*{Acknowledgments}
This work was supported by the Natural Sciences and Engineering 
Research Council of Canada through the CRC grant NC0981.

\small

\setlength{\bibsep}{2pt}

\bibliographystyle{unsrtnat}
\bibliography{refs}

\end{document}